\documentclass[prb,twocolumn,showpacs,nofootinbib,superscriptaddress,floatfix]{revtex4-2}

\usepackage{amsmath,amssymb,bm}
\usepackage{graphicx}
\graphicspath{{./}}
\usepackage{color}
\usepackage{hyperref}
\usepackage{placeins}
\hypersetup{colorlinks=false,pdfborder={0 0 0}}

\newcommand{\Ze}{z_{\rm e}}

\begin{document}

\title{Machine learning zero clustering across the fractional quantum Hall transition}

\author{Dan Ye}
\affiliation{Department of Physics and Chongqing Key Laboratory for Strongly Coupled Physics, Chongqing University, Chongqing 401331, People's Republic of China}
\affiliation{School of Teacher Development, Chongqing University of Education, Chongqing 400065, People's Republic of China}
\author{Jie Li}
\affiliation{Department of Physics and Chongqing Key Laboratory for Strongly Coupled Physics, Chongqing University, Chongqing 401331, People's Republic of China}
\affiliation{College of General Education, Chongqing Polytechnic University of Electronic Technology, Chongqing 401331, People's Republic of China}
\author{Shanni Xie}
\affiliation{Hongshen College, Chongqing University, Chongqing 401331, People's Republic of China}
\author{Wenjun Xiong}
\affiliation{Hongshen College, Chongqing University, Chongqing 401331, People's Republic of China}
\author{Zi-Xiang Hu\thanks{Corresponding author: zxhu@cqu.edu.cn}}
\email{zxhu@cqu.edu.cn}
\affiliation{Department of Physics and Chongqing Key Laboratory for Strongly Coupled Physics, Chongqing University, Chongqing 401331, People's Republic of China}

\begin{abstract}
The zeros of a fractional quantum Hall (FQH) ground state encode its
topological order. We study their statistics across the $\nu=1/3$ transition
in $H(\eta)=(1-\eta)V_1+\eta V_3$. Pinning all but one electron leaves two
unpinned zeros per pinned electron; their displacement ratio
$\zeta=(z_1-\Ze)/(z_2-\Ze)$ is a local, symmetry-invariant descriptor.
Bootstrap densities of $\zeta$ over pinning configurations are classified by
a multilayer perceptron, whose output measures zero clustering. On the disk
the output changes smoothly near $\eta\approx0.32$; for the $N=6$ torus it
turns sharply and crosses $P({\rm ordered})=1/2$ at $\eta=0.409$.
An exact-diagonalization criterion using the energies alone, the sign change
of $dE_0/d\eta=\langle V_3\rangle-\langle V_1\rangle$ within the degenerate
Laughlin multiplet, gives $\eta_c=0.400$, in the same window as the gap
minimum reported previously.
The same protocol applied to rotating dipolar fermions under tilt also
follows the many-body gap minimum, extending the test beyond the
$V_1$--$V_3$ model (Appendix~\ref{app:dipole}).
\end{abstract}


\maketitle

\section{Introduction}

Zeros of a fractional quantum Hall (FQH) wave function encode topological
order~\cite{laughlin1983}. In the lowest Landau level (LLL), $V_1$ alone
produces the exact $\nu=1/3$ Laughlin state~\cite{haldane1983}, in which
pinning all but one electron leaves $m$ zeros per electron, only one required
by the Pauli principle~\cite{halperin1983}. The plasma analogy gives
$g(r)\sim r^{2m}$~\cite{girvin1984} and underlies the magnetoroton~\cite{gmp1986};
zero patterns distinguish Abelian from non-Abelian
states~\cite{wenwang2008,timmel2026} and encode an emergent
metric~\cite{haldane2011}. Cold atoms offer a route to these states through
optical flux lattices~\cite{cooperdalibard2013} or rotation~\cite{cooper2001},
with rotating dipolar gases proposed as a $\nu=1/3$ Laughlin
realization~\cite{baranov2005,qiu2011}.

Beyond the ideal $V_1$ model, longer-range repulsion destabilizes Laughlin
order. The model $H(\eta)=(1-\eta)V_1+\eta V_3$ makes this
one-parameter question tractable: the ground state is exactly Laughlin at
$\eta=0$, and at larger $\eta$ it moves toward a charge-ordered (stripe,
smectic, or bubble) phase~\cite{lam1984,misguich2020}, possibly passing
through a nematic regime~\cite{wang2012,regnault2017}. Gap, structure-factor
and entanglement calculations place the torus critical point near
$\eta_c\approx0.4$~\cite{regnault2017}.

We recently introduced the displacement ratio~\cite{wan2026zero}
\begin{equation}
  \zeta=\frac{z_1-\Ze}{z_2-\Ze},
  \label{eq:zeta}
\end{equation}
where $\Ze$ is a pinned electron and $z_1,z_2$ the two nearest unpinned
zeros. Since $|z_1-\Ze|\le|z_2-\Ze|$, $\zeta$ lies in the unit disk, with
Laughlin clustering at $\zeta\approx-1$. The angular distribution of
$\phi=\arg\zeta$ peaks at $\phi=\pi$ in the Laughlin regime and flattens near
$\eta_c\approx0.4$ as the torus gap minimum softens. Nondegenerate zeros in
Coulomb ground states were noted earlier~\cite{yoshioka1983}, and the
kurtosis of $\phi$ served as a scalar measure~\cite{wan2026zero}.

Neural networks locate phase transitions from raw
configurations~\cite{carrasquilla2017,nieuwenburg2017,carleo2019,huembeli2018,rem2019}
and FQH states~\cite{deng2017,matty2019,zhang2025pca}, or serve as variational
wave functions~\cite{teng2025,abouelkomsan2026}. Such inputs --- full wave
functions, entanglement spectra, or processed data --- are costly and their
indicators hard to interpret. A compact input with fixed geometric meaning
avoids both: its histogram ties directly to zero clustering and can be tested
beyond the training system~\cite{ghosh2025}, though transfer is not guaranteed
even between related phase diagrams~\cite{chertenkov2025}.

The input is the bootstrap histogram of $\zeta$ over pinning configurations:
a translation- and rotation-invariant descriptor built from a few zero
positions. We rasterize it and train a multilayer perceptron (MLP) to
separate $\eta\leq0.2$ (Laughlin) from $\eta\geq0.6$ (charge ordered) on disk
and torus alike. An independent exact-diagonalization (ED) energy derivative
in the degenerate Laughlin multiplet fixes the torus transition without zero
data, and the frozen classifier is applied across geometries. We ask whether
the histogram resolves the transition in each geometry, whether the ML
crossing agrees with ED, and how the descriptor behaves when the interaction
or geometry changes.

\section{Model and methods}
\label{sec:method}

We work in the LLL with $\ell_B=1$. For $N$ electrons in a fixed angular
momentum (disk) or momentum sector (torus), the ground state follows from
Lanczos diagonalization of
\begin{equation}
  H(\eta)=(1-\eta)V_1+\eta V_3 .
  \label{eq:ham}
\end{equation}
The disk uses the lowest-$M$ sector $M=3N(N-1)/2$, $N_{\rm orb}=3N-2$; the
torus uses $\nu=1/3$, $N=6$, $N_{\rm orb}=18$, sector $(K_x,K_y)=(3,9)$,
which contains the $V_1$ zero mode. Since the periodic Laughlin--Jastrow state
factorizes into center-of-mass and relative parts~\cite{haldane1985b,greiter2016},
zeros shared by the degenerate ground states belong to the relative part.

Pinning $N-1$ electrons at $w_1,\ldots,w_{N-1}$ leaves a conditional wave
function,
\begin{align}
  p_{\bm w}(z)&=\sum_{k}c_k z^k \quad\text{(disk)}, \label{eq:conddisk}\\
  p_{\bm w}(z)&=\sum_k c_k\, f_k(z)\quad\text{(torus)}, \label{eq:condtorus}
\end{align}
where $c_k$ come from the ED expansion. On the disk, zeros are located by
companion-matrix or Durand--Kerner root finding; on the torus by a
winding-number search and Newton iteration, wrapping displacements into the
minimum-image cell. Disk roots were cross-checked against companion-matrix
solves of the same polynomial. Pauli-pinned zeros are excluded; the two
closest remaining zeros are ordered by $|z-\Ze|$ before forming
$\zeta=(z_1-\Ze)/(z_2-\Ze)$ via Eq.~\eqref{eq:zeta}, so the assignment is
unambiguous and $|\zeta|\le1$ holds by construction. A Laughlin state gives
$\zeta\approx-1$ ($\phi\approx\pi$); the peak vanishes when clustering is lost.
Since one configuration yields few $\zeta$ values, the classifier uses their
distribution over many random pinning configurations~\cite{wan2026zero}.

For each $\eta$ we generate $N_{\rm cfg}$ such configurations --- $N-1$
frozen electrons drawn uniformly inside a disk of radius $6\ell_B$ (disk) or
in the fundamental cell (torus) --- and solve the conditional polynomial for
each, giving a pool $\{\zeta^{(i)}\}_{i=1}^{N_{\rm cfg}(N-1)}$. One input
draws $n_b$ configurations {\em with replacement} and bins the $n_b(N-1)$
values on a grid over $\mathrm{Re}\,\zeta,\mathrm{Im}\,\zeta\in[-L,L]$,
\begin{equation}
  I_{mn}=\sum_{i\in\mathcal B}
  \mathbf{1}\!\left[\zeta^{(i)}\in{\rm cell}\,(m,n)\right],
  \qquad \bm x=\frac{\log(1+\bm I)-\mu}{\sigma},
  \label{eq:image}
\end{equation}
where the logarithm suppresses shot noise in nearly empty bins but keeps the
$\zeta\approx-1$ peak. The flattened image $\bm x\in\mathbb{R}^{G^2}$ is
standardized with training-set mean $\mu$ and variance $\sigma$;
Table~\ref{tab:setup} lists $G$, $L$, $n_b$ and images per $\eta$.

A fully connected multilayer perceptron (MLP)~\cite{pedregosa2011} has $G^2$
inputs, hidden layers $(128,32)$ (disk) or $(64)$ (torus), and a two-unit
softmax output with $p_1$ the ordered-phase probability:
\begin{align}
  \bm h^{(\ell)}&=\mathrm{ReLU}\!\left(W^{(\ell)}\bm h^{(\ell-1)}
  +\bm b^{(\ell)}\right), \label{eq:mlp}\\
  \bm p&=\mathrm{softmax}\!\left(W^{(L)}\bm h^{(L-1)}+\bm b^{(L)}\right).
  \nonumber
\end{align}
Training minimizes the cross-entropy with an $L_2$ penalty,
\begin{align}
  \mathcal L=&-\frac{1}{N_{\rm tr}}\sum_{\mu}
  \left[y_\mu\ln p_1^{(\mu)}+(1-y_\mu)\ln p_0^{(\mu)}\right]
  \nonumber\\
  &+\frac{\alpha}{2}\sum_{\ell}\|W^{(\ell)}\|_F^2 ,
  \label{eq:loss}
\end{align}
with Adam (learning rate $10^{-3}$), $\alpha=10^{-3}$, early stopping on a
$10\%$ validation split (patience 10), and caps of 800 (disk) or 400 (torus)
iterations; all seeds are fixed. A fully connected net is used because
$\zeta$ is already translation- and rotation-invariant, so the images carry
no spatial motifs for weight sharing.

Labels use only the unambiguous ends: $\eta\leq0.2$ Laughlin ($y=0$),
$\eta\geq0.6$ charge ordered ($y=1$). The 21-point scan
$\eta=0,0.05,\ldots,1$ withholds $\eta=0.25,0.30,\ldots,0.55$, so the output
there is a prediction. The order parameter is
$P({\rm ordered})=N_{\rm img}^{-1}\sum_\mu p_1^{(\mu)}$ over bootstrap images;
$\eta_c^{\rm ML}$ comes from linear interpolation in the withheld window.
The disk uses the labeled endpoints $\eta=0.2,0.6$ because its output changes
gradually across the whole window and does not cross $1/2$ between adjacent
points; the torus uses the two bracketing grid points because its output turns
sharply and saturates by $\eta=0.5$. Both protocols are fixed before inspecting
the crossings. Curves show the raw output at all 21 $\eta$,
averaged over eight seeds to suppress initialization noise;
Appendix~\ref{app:finite} instead uses per-seed interpolation with sixteen
seeds. For the disk, 600 configurations from an independent seed give the
held-out accuracy; for the torus, 12 pool bootstraps estimate sensitivity to
the finite configuration sample (Sec.~\ref{sec:results}).

\begin{table}[b]
\caption{Data and training parameters. $N_{\rm cfg}$ is the number of pinning
configurations per $\eta$; ``batch'' is the number of configurations pooled
into one image, and ``images'' the number of bootstrap images per $\eta$ used
in training. Both geometries are averaged over eight training seeds.}
\label{tab:setup}
\begin{ruledtabular}
\begin{tabular}{lcc}
 & disk & torus ($N=6$) \\
\hline
$\eta$ grid (spacing) & 0--1 (0.05) & 0--1 (0.05) \\
held-out $\eta$ values & 7 & 7 \\
$N_{\rm cfg}$ per $\eta$ & 5000 & 5000 \\
zeros per config ($N-1$) & 5 & 5 \\
grid $G\times G$ & $48\times48$ & $32\times32$ \\
range $L$ & 1.15 & 1.15 \\
configs per image $n_b$ & 200 & 100 \\
images per $\eta$ & 30 & 20 \\
hidden layers & $(128,32)$ & $(64)$ \\
activation & ReLU & ReLU \\
optimizer & Adam & Adam \\
$L_2$ penalty $\alpha$ & $10^{-3}$ & $10^{-3}$ \\
max iterations & 800 & 400 \\
training seeds (ensemble) & 8 & 8 \\
\end{tabular}
\end{ruledtabular}
\end{table}

Table~\ref{tab:setup} uses different resolutions, pooling and network sizes
for the two geometries, set by zero statistics rather than the transition:
the disk's sharp $\zeta=-1$ peak needs $n_b=200$, while the diffuse torus
needs only $100$. Retraining the $N=6$ net with the full disk parameter set
(5000 configurations and eight seeds unchanged) moves the crossing from
$0.409$ to $0.344$, farther from ED's $0.400$, and widens the seed spread from
$0.006$ to $0.008$; the higher endpoint accuracy ($0.990$ vs $0.934$) merely
reflects easier label separation.

Two baselines on the same $N=6$ pools test what the MLP adds. Rescaled
kurtosis of $\arg\zeta$ (after shifting the Laughlin peak off the $\pm\pi$
branch cut) gives $P=1/2$ at $\eta=0.383$; logistic regression on the kurtosis,
mean $|\zeta|$ and the fraction with $|\arg\zeta|<0.2\pi$ gives $0.337$ with
the same labels, seeds and sampling. Both lie farther from ED's $0.400$ than
the MLP's $0.409$, though the differences are of order half the grid spacing
and the logistic value falls near the disk crossover. In this setting the full
$\zeta$ density used nonlinearly gives the readout closest to the ED criterion.

Varying one setting at a time (Table~\ref{tab:sens}) keeps the crossing within
$0.02$ of the default for hidden width, $L_2$ penalty, iteration cap, raster
size ($24$--$48$) or configurations per image ($100$--$200$). Only $n_b=50$ or
two hidden layers shift the midpoint to $0.347$, by undersampling or
overfitting; these are not used. The crossing is thus not tied to one $G$,
$n_b$, $\alpha$ or width.

\begin{table}[t]
\caption{Sensitivity of the $N=6$ torus crossing to one parameter at a time.
Here $G$ is the raster size, $n_b$ the configurations per image, $h$ the
hidden-layer width, and ``iter'' the iteration cap. The crossing is from the
eight-seed mean $P(\eta)$ curve; all other settings are as in
Table~\ref{tab:setup}.}
\label{tab:sens}
\small
\begin{ruledtabular}
\begin{tabular}{lccccc}
 & ref & $G24$ & $G48$ & $n_b50$ & $n_b200$ \\
crossing & 0.409 & 0.405 & 0.391 & 0.347 & 0.412 \\
\hline
 & $\alpha10^{-2}$ & $\alpha10^{-4}$ & $h32$ & $h128$ & iter 800 \\
crossing & 0.409 & 0.409 & 0.409 & 0.403 & 0.409 \\
\end{tabular}
\end{ruledtabular}
\end{table}

\section{Results}
\label{sec:results}

\begin{figure}
\includegraphics[width=\columnwidth]{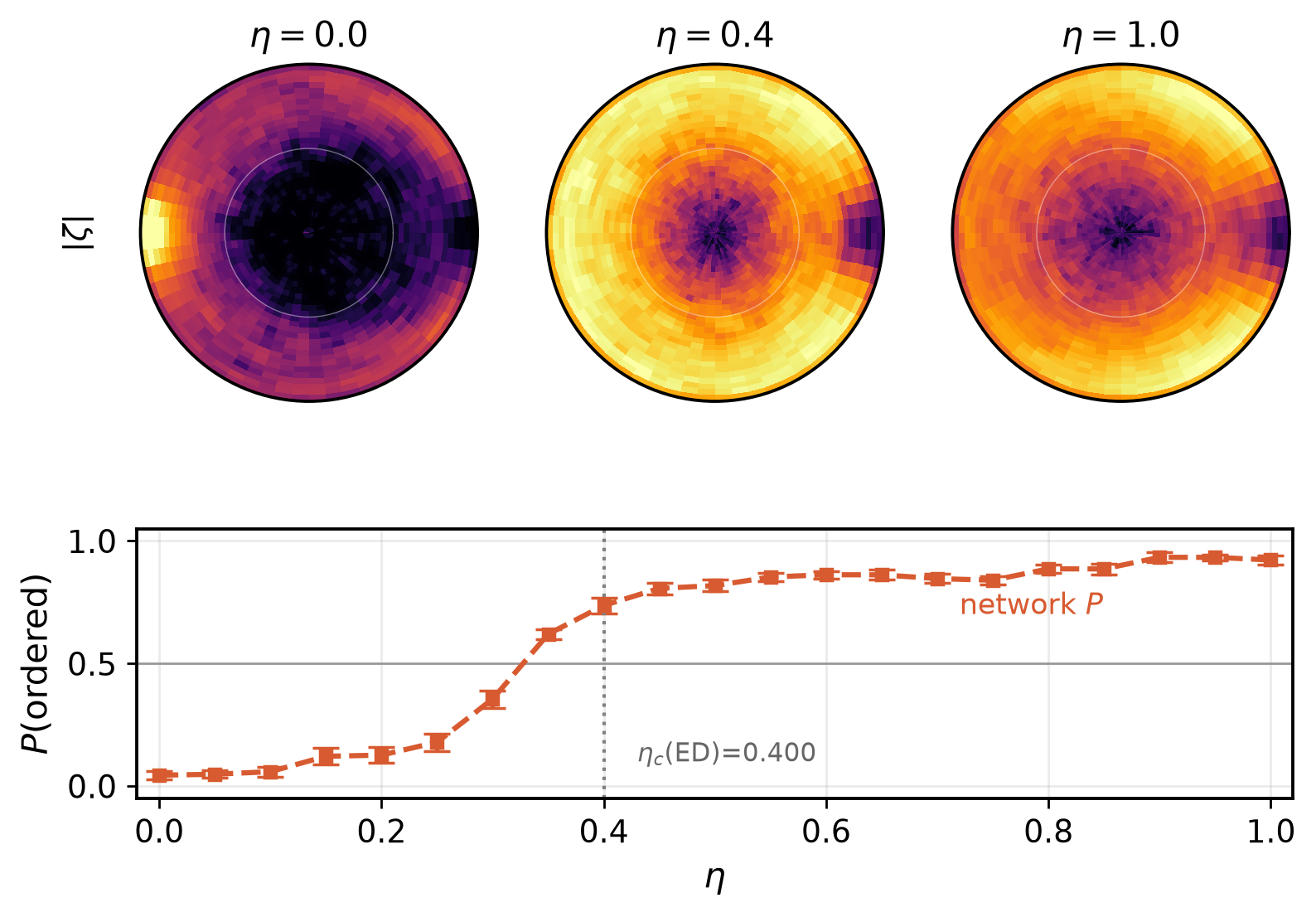}
\caption{(Color online) Disk geometry, $H=(1-\eta)V_1+\eta V_3$. Upper panels:
$\zeta$ density maps in polar coordinates (radius $|\zeta|$, angle
$\varphi=\arg\zeta$ measured from the right) for $\eta=0$, $0.4$ and $1$; the
weight near $\zeta\approx-1$ at small $\eta$ spreads as $\eta$ grows. Each
map is mildly smoothed and normalized to its own 99.5th percentile, so only
relative densities within a panel are meaningful. Lower panel: network
output $P({\rm ordered})$ at all 21 values of $\eta$, averaged over eight
training seeds (error bars are the standard error of the mean); the change of
slope occurs near $\eta\approx0.32$. The dotted line marks the ED critical
value from the torus.}
\label{fig:disk}
\end{figure}

Figure~\ref{fig:disk}: at $\eta=0$ the maps concentrate near
$\varphi\simeq\pi$, $|\zeta|\simeq1$, flattening as clustering is lost. On
independent configurations the network reaches $0.995\pm0.002$ accuracy
(mean $\pm$ SEM, eight seeds), and the output rises smoothly through the
seven held-out points, giving $\eta_c\simeq0.324\pm0.005$.

The disk crossover is broad because it lies in one non-degenerate sector,
$M=3N(N-1)/2$: successive ground-state overlaps
$|\langle\psi(\eta)|\psi(\eta+0.05)\rangle|$ stay above $0.977$ over
$\eta=0.30$--$0.40$, where clustering and output change most, with no level
crossing. The sharp torus transition instead comes from crossing degenerate
multiplets; the disk shows that $\zeta$ encodes the change, the torus resolves
a critical point.

\begin{figure}
\includegraphics[width=\columnwidth]{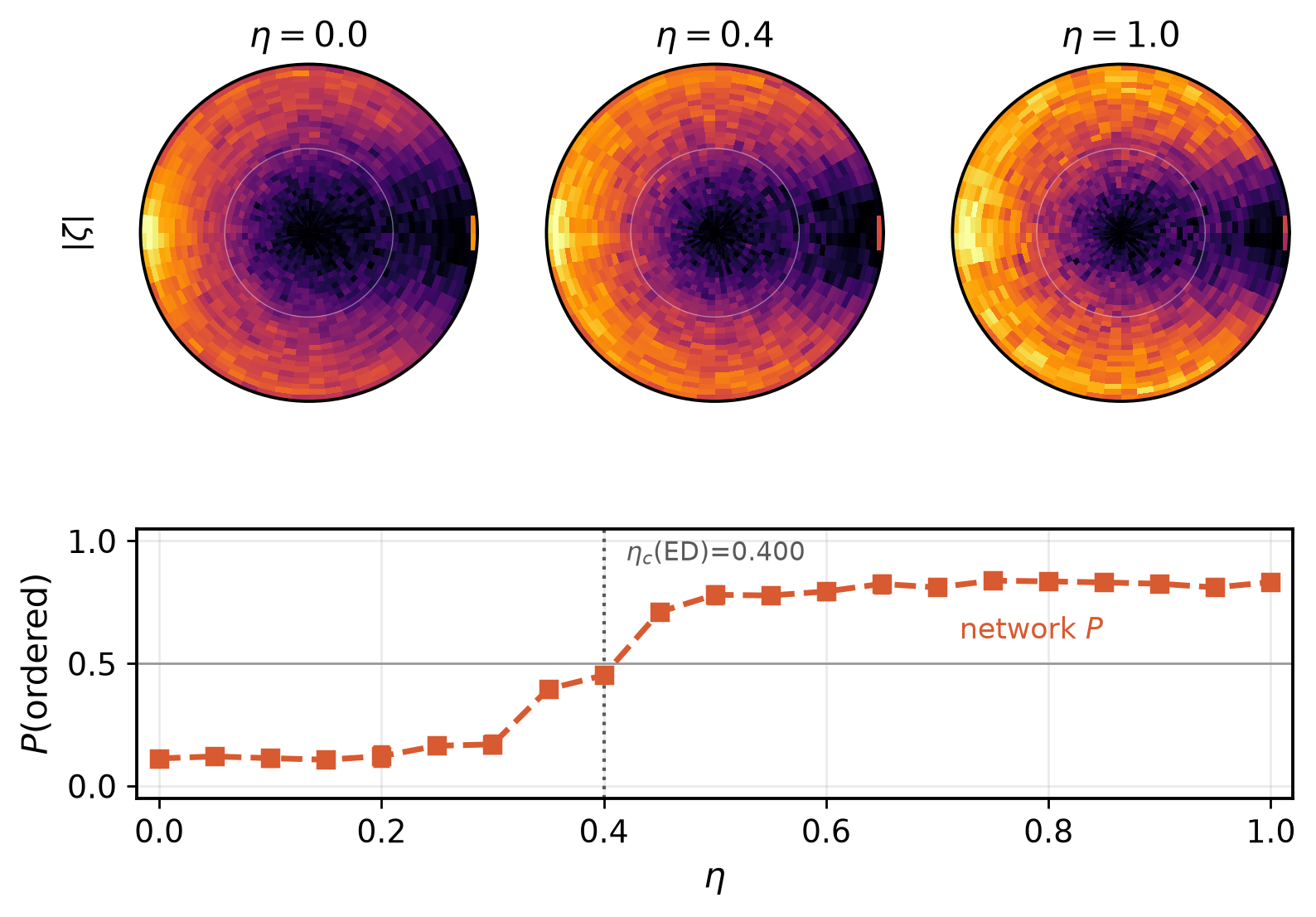}
\caption{(Color online) Torus geometry, $N=6$, $(K_x,K_y)=(3,9)$, with
5000 pinning configurations per $\eta$. Upper panels: $\zeta$ density maps
in polar coordinates for $\eta=0$, $0.4$ and $1$; each map is mildly smoothed
and stretched over its own 5th--99.9th percentile range, so only relative
densities within a panel are meaningful. Lower panel: network
output $P({\rm ordered})$ at all 21 values of $\eta$, averaged over eight
seeds (error bars are the standard error of the mean). The rise occurs near
$\eta\simeq0.4$ and saturates for $\eta\geq0.5$.}
\label{fig:torus}
\end{figure}

On the torus a threefold degenerate Laughlin multiplet replaces the boundary.
We use the $N=6$ zero-mode sector, 5000 configurations per $\eta$ and the
protocol of Table~\ref{tab:setup}. Figure~\ref{fig:torus}: the seed-averaged
output crosses $1/2$ at $\eta=0.409$ (held-out accuracy $0.934$). We quote the
ensemble-curve crossing as the main $N=6$ estimate because it is the readout
used consistently across geometries and sizes; its uncertainty is bounded by
the two alternative readouts below, both within the grid spacing. Per-seed
linear crossings (Appendix~\ref{app:finite}) give $0.386\pm0.008$, and sixteen
pool bootstraps give $0.402\pm0.014$ (SD; 95\% CI $[0.370,0.414]$), containing
ED's $0.400$. The offsets reflect the finite seed ensemble (per-seed curves
interpolate before averaging) and the finite configuration pool; neither
replaces the main result.

\begin{figure}
\includegraphics[width=\columnwidth]{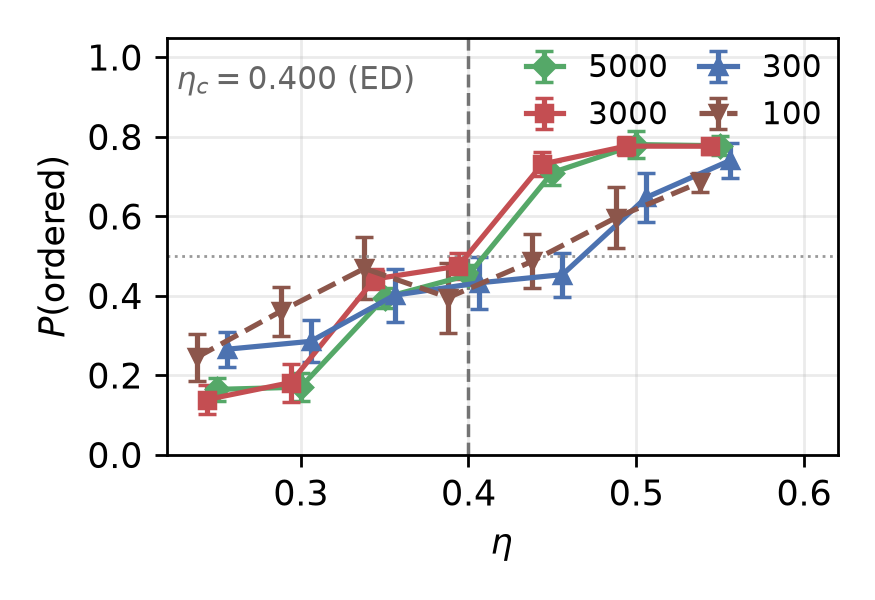}
\caption{(Color online) Convergence of the order parameter with the number of
pinning configurations per $\eta$ (100, 300, 3000 and 5000, from the legend).
Curves are averaged over eight training seeds; error bars are the standard
error of the mean. The $P=1/2$ crossing moves from $\eta\simeq0.46$ to
$\eta=0.409$ as the pool grows, approaching the ED value $\eta_c=0.400$
(dashed line).}
\label{fig:conv}
\end{figure}

Figure~\ref{fig:conv} isolates the pool-size effect. The 100 and 300 pools
are nested in the 3000 sample, and the 5000 pool adds 2000 from a fresh seed;
curves average over eight seeds. The $P=1/2$ crossing moves from
$\eta\simeq0.46$ for small pools to $0.409$ at 5000, within $0.009$ of ED's
$0.400$; a second pool bootstrap brackets the same value. Held-out accuracy
falls from $0.991$ (300) to $0.934$ (5000) as larger pools make endpoints less
separable, so the crossing is the more robust indicator and the 5000 curve is
used throughout.

Since the network never sees energies, we check it against an ED criterion
computed from the spectra alone. The three $V_1$ zero-mode sectors
$K_x=3$, $K_y\in\{3,9,15\}$ stay exactly degenerate over the whole $\eta$
range (to machine precision), so this is a branch extremum within one
multiplet rather than a crossing between sectors. On a continuously
connected branch $dE_0/d\eta=\langle V_3\rangle-\langle V_1\rangle$ changes
sign where the two pseudopotential expectations balance; the resulting
maximum of $E_0(\eta)$ marks the finite-size softening of the spectrum, with
the intra-multiplet gap reaching its minimum nearby, as in earlier finite-size
studies~\cite{haldane1985a}. Both readouts come from the same ground states ---
one from their zeros, the other from their energies --- so their agreement is
a consistency check on the descriptor, not an independent measurement.

\begin{figure}
\includegraphics[width=\columnwidth]{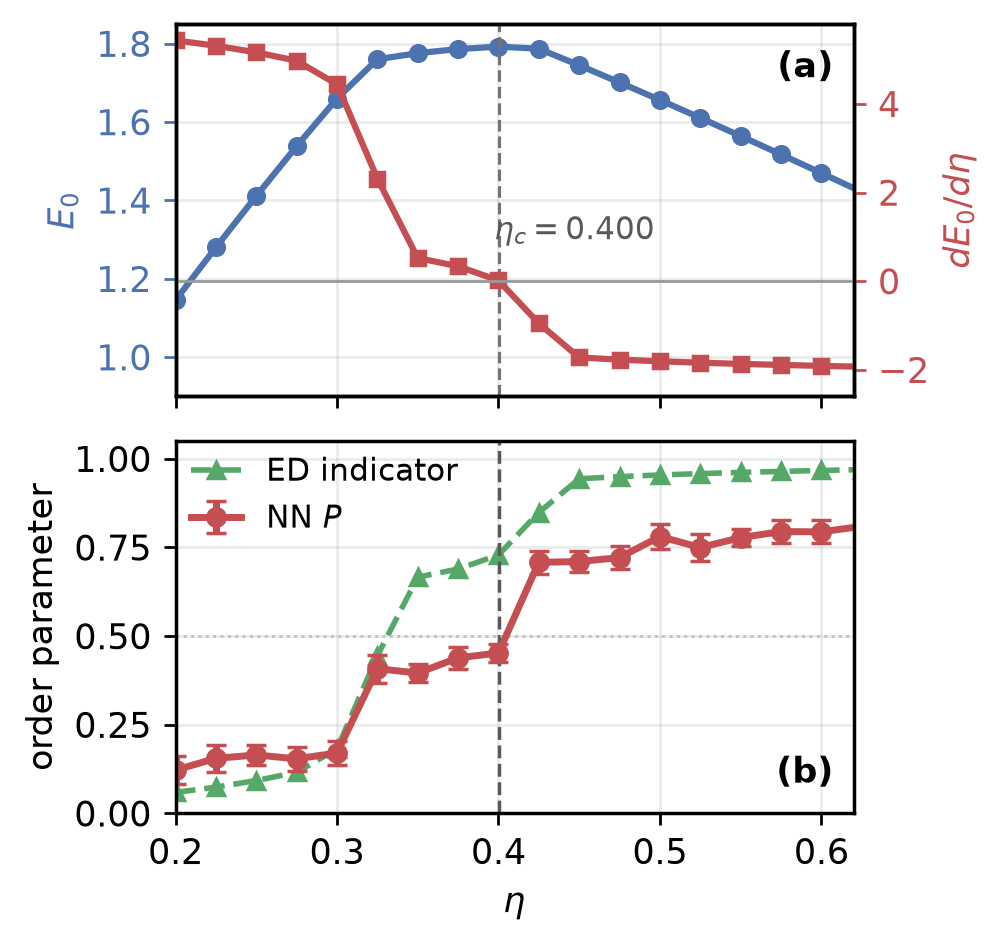}
\caption{(Color online) ED and neural-network indicators for the $N=6$ torus
on a common $\eta$ axis. (a) $E_0(\eta)$ of the degenerate Laughlin multiplet
($K_x=3$, $K_y=3,9,15$, blue, left axis) peaks where
$dE_0/d\eta=\langle V_3\rangle-\langle V_1\rangle$ (red, right axis) crosses
zero at $\eta_c=0.400$ (dashed line). (b) The rescaled ED derivative
(triangles, step $0.025$) and the network output $P({\rm ordered})$ (circles;
error bars are the standard error of the mean over eight seeds). The network
is evaluated on the 21-point grid plus eight extra held-out points at $0.025$
spacing through the transition. The two turnovers fall in the same window.}
\label{fig:ednn}
\end{figure}

Figure~\ref{fig:ednn}: $E_0(\eta)$ peaks and the derivative crosses zero at
$\eta=0.400$ on a $0.025$ grid, without zero sampling or the network; earlier
gap calculations place the minimum near $\eta\simeq0.4$~\cite{regnault2017},
where clustering also changes~\cite{wan2026zero}. Panel (b) rescales both
indicators; eight extra held-out points shift the midpoint by less than the
$0.05$ spacing, so the quoted value stays that of the 21-point grid. Both
curves turn over in the same window.

\section{Discussion and conclusion}
\label{sec:discuss}

The two geometries give the same physics at different resolutions. The disk
crossover near $\eta\approx0.32$ is continuous within a single non-degenerate
Laughlin sector and does not mark a critical point. The torus supports three
degenerate zero-mode sectors, where the output turns sharply between
$\eta=0.35$ and $0.45$ and the ED derivative places $\eta_c=0.400$; the
network crossing $0.409$ differs by $0.009$, below the $0.05$ grid spacing.
With 5000 configurations the crossing is resolved to one or two grid steps.

Both criteria were applied at $N=5,7,8$ with the same pipeline
(Appendix~\ref{app:finite}). Their central values rise monotonically with $N$
and agree to within $0.025$ at each size. The quoted $\eta_c=0.400$ is the
$N=6$ value; no thermodynamic extrapolation is attempted.

\begin{figure}
\includegraphics[width=\columnwidth]{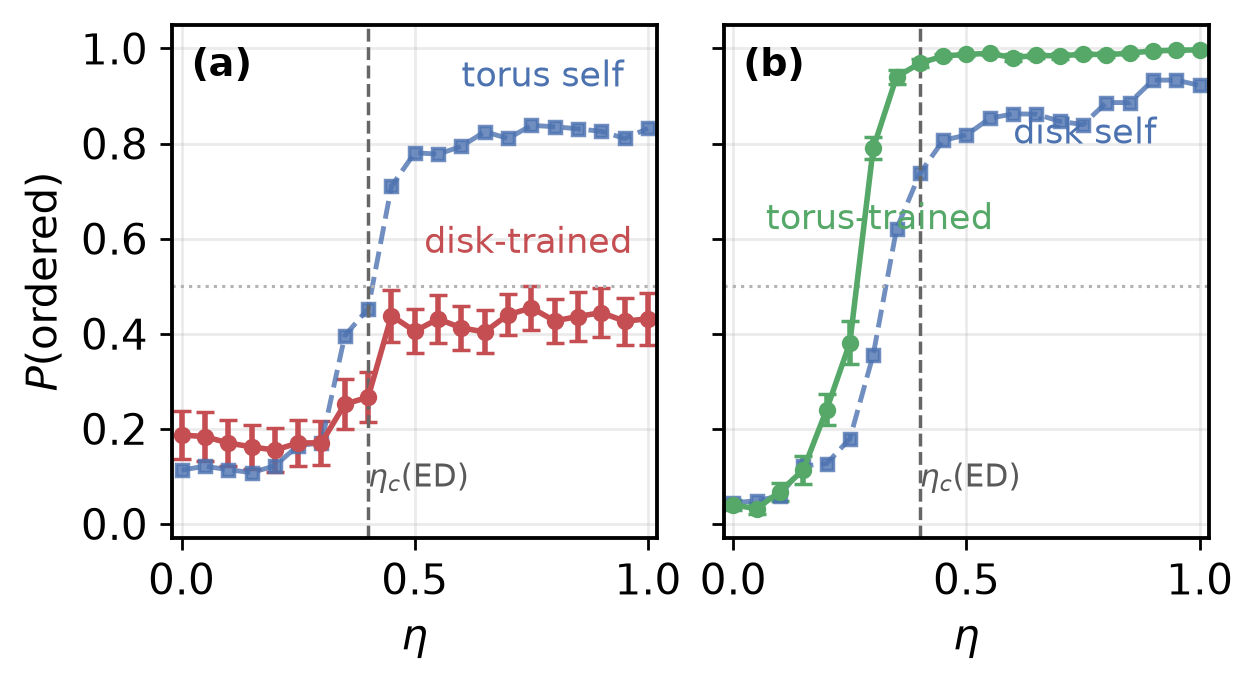}
\caption{(Color online) Cross-geometry transfer of the $\zeta$ classifier,
with the same-geometry networks drawn for reference. (a) A frozen
disk-trained network applied to torus images leaves $P({\rm ordered})$ below
$1/2$. (b) The reverse transfer, torus to disk, gives a crossing at
$\eta=0.265$, offset from the native disk value $\eta\simeq0.324$. Dashed lines mark $\eta_c$(ED) $=0.400$; error bars are the
standard error over eight training seeds.}
\label{fig:transfer}
\end{figure}

Freezing a trained classifier and applying it across geometries gives an
asymmetric result: a torus-trained network locates a disk crossover at
$\eta\simeq0.265$ (below the native disk value $0.324$), whereas the
disk-trained network saturates below $P=1/2$ on the torus
(Fig.~\ref{fig:transfer}). The asymmetry follows from the input: the disk
$\zeta$ peak is sharper than the torus one, so a criterion learned on the
broader distribution still recognizes the sharper peak, but not the reverse.
Similar dependence on the training phase diagram has been reported
before~\cite{huembeli2018,chertenkov2025}.

The criterion also applies to rotating dipolar fermions under tilt, where it
follows the many-body gap minimum and the onset of zero-cloud anisotropy
(Appendix~\ref{app:dipole}).

Bootstrap images of $\zeta$ give a compact, symmetry-invariant readout of
the transition in $H(\eta)=(1-\eta)V_1+\eta V_3$. The disk output changes
smoothly near $\eta\approx0.32$, as expected within one Laughlin sector;
the torus crossing at $\eta=0.409$ for $N=6$ is consistent with the ED
spectral value $0.400$ to within the grid spacing. This agreement survives changes of
the raster and network settings, holds at $N=5,7,8$, and extends to rotating
dipolar fermions, where the crossing follows the gap minimum. Loss of zero
clustering and softening of the spectrum therefore mark the same transition.
The input needs only zero positions and is invariant under translations and
rotations, so no alignment, overlap matrix, or wave-function sampling is
required; the construction can be carried to other filling factors once the
model-state zero pattern is known.

\section{Data availability}
The exact-diagonalization spectra, conditional-wave-function zero data,
classification outputs and analysis scripts generated for this study are
available from the corresponding author upon reasonable request.

\begin{acknowledgments}
This work was supported by the National Natural Science Foundation of China under Grant Nos.~12474140 and 12547101, and by the Fundamental Research Funds for the Central Universities under Grant No.~2025CDJ-IAISYB-029 and 2026CDJZKPT-10.
\end{acknowledgments}

\appendix
\section{Finite-size check of the two critical-point criteria}
\label{app:finite}

The number quoted in the main text belongs to $N=6$. To see how the
critical point moves with system size we repeat both criteria at $N=5$,
$7$ and $8$, all torus sizes that support the full threefold Laughlin
multiplet. For the network, the $21$-point $\eta$ grid and rasterization are
unchanged; all four sizes use 5000 configurations per $\eta$ and sixteen
training seeds to reduce the seed-to-seed scatter. Only the momentum sector
changes, from
$K_x=0$, $K_y\in\{0,5,10\}$ at $N=5$ and $K_x=3$, $K_y\in\{3,9,15\}$ at
$N=6$ to $K_x=0$, $K_y\in\{0,7,14\}$ at $N=7$ and $K_x=4$,
$K_y\in\{4,12,20\}$ at $N=8$. Within each set the three momenta are
exactly degenerate at $\eta=0$ (verified to machine precision) and through
the transition, so the choice of representative does not affect the
estimate.

\begin{figure}
\includegraphics[width=\columnwidth]{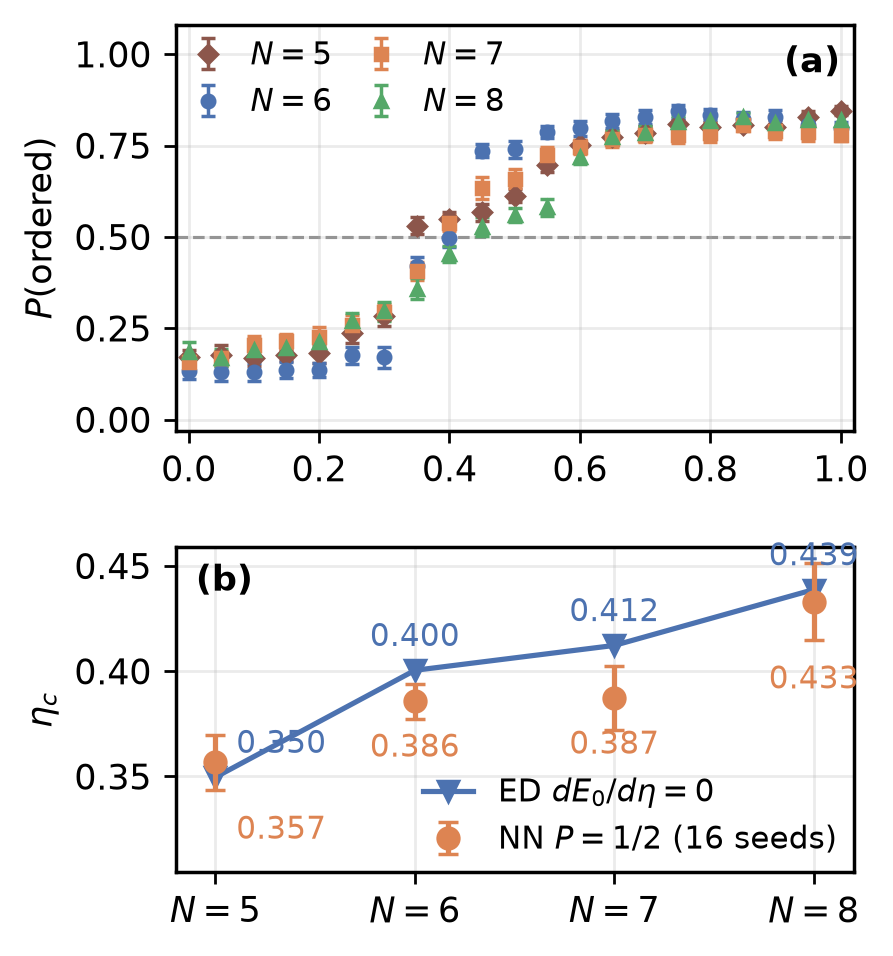}
\caption{(Color online) Finite-size behavior of the two critical-point
criteria on the torus. (a) Network order parameter $P({\rm ordered})$
against $\eta$ for $N=5$ (diamonds), $N=6$ (circles), $N=7$ (squares) and
$N=8$ (triangles), averaged over sixteen seeds, all with 5000
configurations per $\eta$. Error bars are the standard
error of the mean. Dotted lines mark the $P=1/2$ crossings.
(b) Critical point against system size. The ED branch extremum (filled
triangles) and the network crossing from sixteen-seed linear interpolation
(filled circles) both rise over $N=5,6,7,8$ and agree to within $0.025$ at
each size. Error bars in both panels are the standard error of the mean over
sixteen seeds.}
\label{fig:finite}
\end{figure}

At $N=5$ the ED criterion gives $\eta_c=0.350$; at $N=6$ it rises to
$0.400$, at $N=7$ to $0.412$, and at $N=8$ to $0.439$, a monotone sequence
over all four sizes. The network readout follows the same trend: the
sixteen-seed linear crossings give $0.357\pm0.013$, $0.386\pm0.008$,
$0.387\pm0.015$ and $0.433\pm0.018$ at $N=5$, $6$, $7$ and $8$, agreeing
with ED to within $0.025$ at each size, below the $0.05$ grid spacing.
From $N=6$ to $N=8$ the network crossing shifts up by $0.047$, with a paired
$95\%$ confidence interval $[0.019,0.076]$; the interval excludes zero, so
this drift is resolved at the $95\%$ level by the network readout alone.
The ED shift over the same sizes is $0.038$.

At $N=5$, with only $N-1=4$ zeros per configuration, the ensemble
$P({\rm ordered})$ curve jumps from $0.28$ at $\eta=0.30$ to $0.53$ at
$0.35$ and then climbs slowly, reaching $0.85$ at $\eta=1$. This shape makes
the logistic fit window dependent: over $\eta\in[0.15,0.70]$ it returns
$0.386\pm0.013$, drifts to $0.360$ when the upper bound is reduced to
$0.55$, and individual seeds scatter over $[0.256,0.439]$. This fit is
therefore not used as the readout at this size. Linear interpolation has no
fit window and is applied identically at all four sizes; it yields
$0.357\pm0.013$ at $N=5$, consistent with the ED value $0.350$. The per-seed
spread there is $0.052$, comparable to $0.061$ and $0.073$ at $N=7$ and $8$,
so the smallest torus does not give an unusually noisy crossing under this
estimator. The apparent instability comes from the logistic fit form rather
than insufficient sampling.

The eight-seed ensemble gives a non-monotone ordering at the larger sizes
($0.402$ at $N=6$ versus $0.396$ at $N=7$), because the $N=7$ curve does not
saturate monotonically above $\eta=0.45$ and biases the interpolated
midpoint. Sixteen seeds and the same estimator at every size remove this
bias and restore the monotone order. The two criteria then rise together
across all four sizes, one from the ground-state energy, the other from zero
positions alone; with the enlarged pools the network drift from $N=6$
to $N=8$ is resolved at the $95\%$ level, as noted above. Within this
sampling budget, the agreement of the two central-value trends is the
finite-size check.

We do not extrapolate to the thermodynamic limit: with only four sizes, any
fitted intercept would depend on the fitting form. The transition is present
at every size studied, and $\eta_c\simeq0.4$ is a property of these small
tori, not a bulk value.

\section{Transferability to a dipolar system under tilt}
\label{app:dipole}

\begin{figure}[t]
\includegraphics[width=0.88\columnwidth]{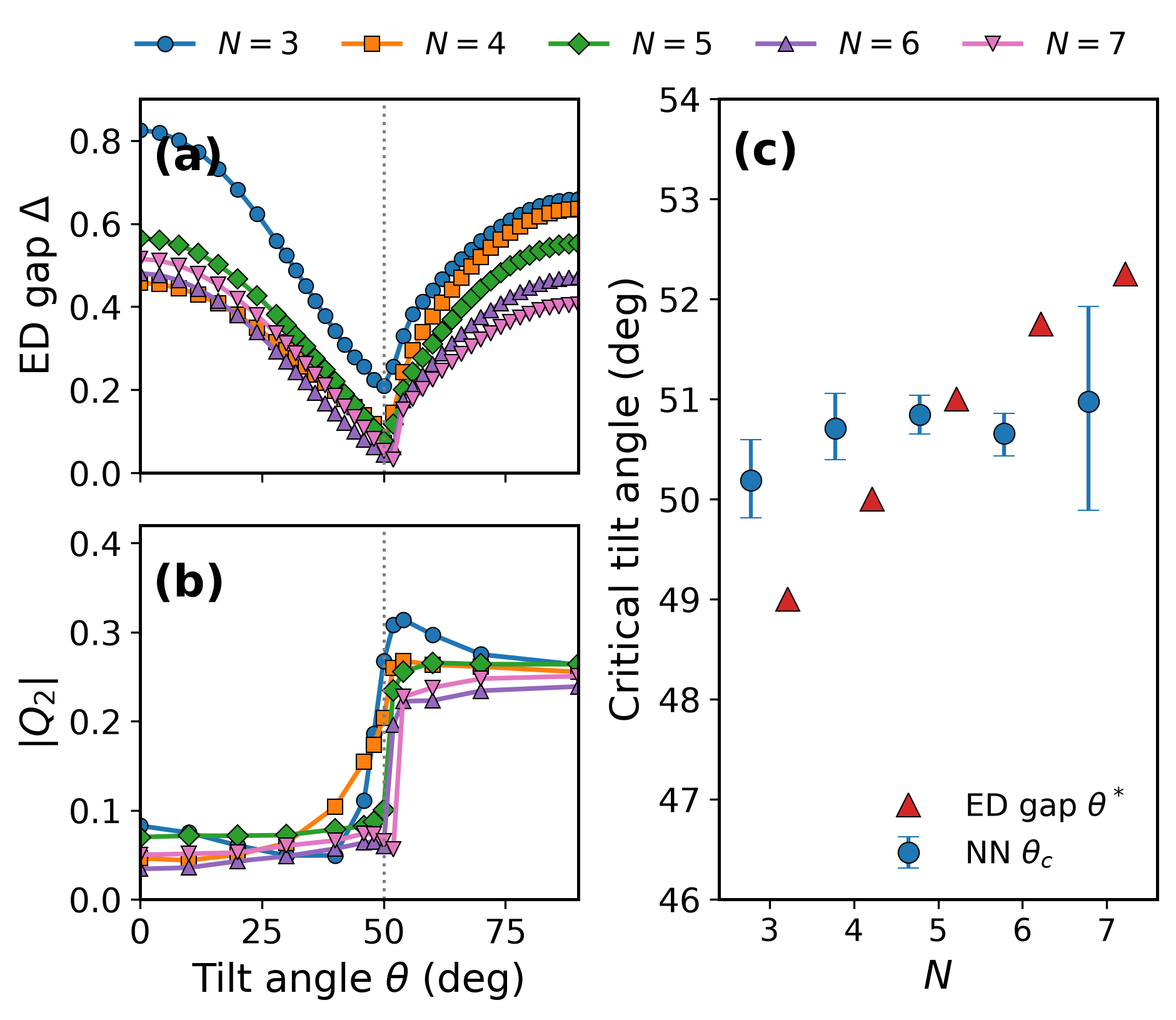}
\caption{(Color online) Dipolar check on the torus, $N=3$ (circles), $4$
(squares), $5$ (diamonds), $6$ (upward triangles), $7$ (downward
triangles). (a) ED gap $\Delta$ and (b)
zero-cloud $C_2$ order parameter $|Q_2|$ versus tilt angle $\theta$ over
$0^\circ$--$90^\circ$; the gap minimum and the onset of zero-cloud $C_2$
anisotropy occur in the same window near $50^\circ$ (dotted line), showing
that the softening of the energy gap and the buildup of zero-cloud order
coincide. (c) Network $P=1/2$
crossing (circles, $95\%$ bootstrap intervals) versus ED gap angle
(triangles); the two agree within the quoted intervals at all sizes.}
\label{fig:dipole}
\end{figure}

To check that the classifier responds to ground-state structure rather than
to the specific $V_1$--$V_3$ model, we apply the same protocol to a rotating
dipolar Fermi gas \cite{hu2018,baranov2005,qiu2011,tang2018,yuan2026}, where
tilting the dipoles by an angle $\theta$ away from the layer normal changes
the interaction from isotropic to anisotropic and drives the $\nu=1/3$
state towards a different phase. The dipoles are confined to a quasi-2D
layer and rotate with angular velocity $\Omega\hat z$; in the co-rotating
frame the Coriolis force replaces the Lorentz force, so rotation supplies
the flux and at fast rotation the interaction stabilizes the FQH liquid.
The dipole axis is $\hat{\mathbf d}=(\sin\theta,0,\cos\theta)$, with its
in-plane projection along $x$. The bare interaction
\begin{equation}
V_{dd}(\mathbf r)=\frac{d^2}{r^3}\big[1-3(\hat{\mathbf d}\cdot\hat{\mathbf r})^2\big]
\end{equation}
is isotropic for $\theta=0$ and develops a $C_2$ anisotropy as $\theta$
increases; the $r\to0$ singularity is cut off by the layer width. After
projection to the lowest Landau level \cite{hu2018} the interaction takes
the form
\begin{equation}
V(\mathbf q;\theta)\ \propto\ \cos^2\theta\,[2-3F(x)]
+\sin^2\theta\,[-1+3F(x)\cos^2\phi_q],
\end{equation}
where $F(x)=\sqrt{\pi}\,x\,e^{x^2}{\rm erfc}(x)$ and $\cos^2\phi_q=q_x^2/
|\mathbf q|^2$. The first term is the isotropic vertical-dipole repulsion
that supports the $\nu=1/3$ Laughlin state at $\theta=0$; the second grows
with tilt and introduces a $C_2$ anisotropy through $\cos^2\phi_q$. The tilt
therefore drives a transition from the isotropic Laughlin liquid to an
anisotropic state; this is the transition probed below.

The calculation is performed for $N=3,4,5,6,7$ at $\nu=1/3$, in the zero-mode
momentum sector $K=N(N-1)/2\bmod N_\phi$ with $N_\phi=3N$. Two diagnostics
are computed on the same footing. First, the ED gap $\Delta=E_1-E_0$ within
this sector, scanned over $0^\circ\leq\theta\leq90^\circ$. Second, the
zero-cloud $C_2$ order parameter
\begin{equation}
|Q_2|=\Big|\Big\langle\Big(\frac{z_\alpha}{|z_\alpha|}\Big)^2\Big\rangle\Big|,
\end{equation}
where $z_\alpha$ is the displacement of a conditional zero from the
circular-mean center of the pinned-electron configuration (the minimum-image
convention is used on the torus). This is the rotationally invariant $C_2$
quadrupole of the zero cloud, the same quantity used in the disk study
\cite{hu2018}; it measures the global anisotropy of the zero distribution,
not the displacement of individual zeros from their nearest electron.
Figures~\ref{fig:dipole}(a) and~\ref{fig:dipole}(b) place both diagnostics on
a common angular axis. $\Delta(\theta)$ falls to a minimum and rises again,
while $|Q_2|$ stays small in the isotropic regime and rises steeply to a
plateau. The two changes occur in the same window: the Laughlin state at
small tilt gives way to an anisotropic state with a $C_2$-deformed zero
cloud.

\begin{figure}[t]
\includegraphics[width=0.82\columnwidth]{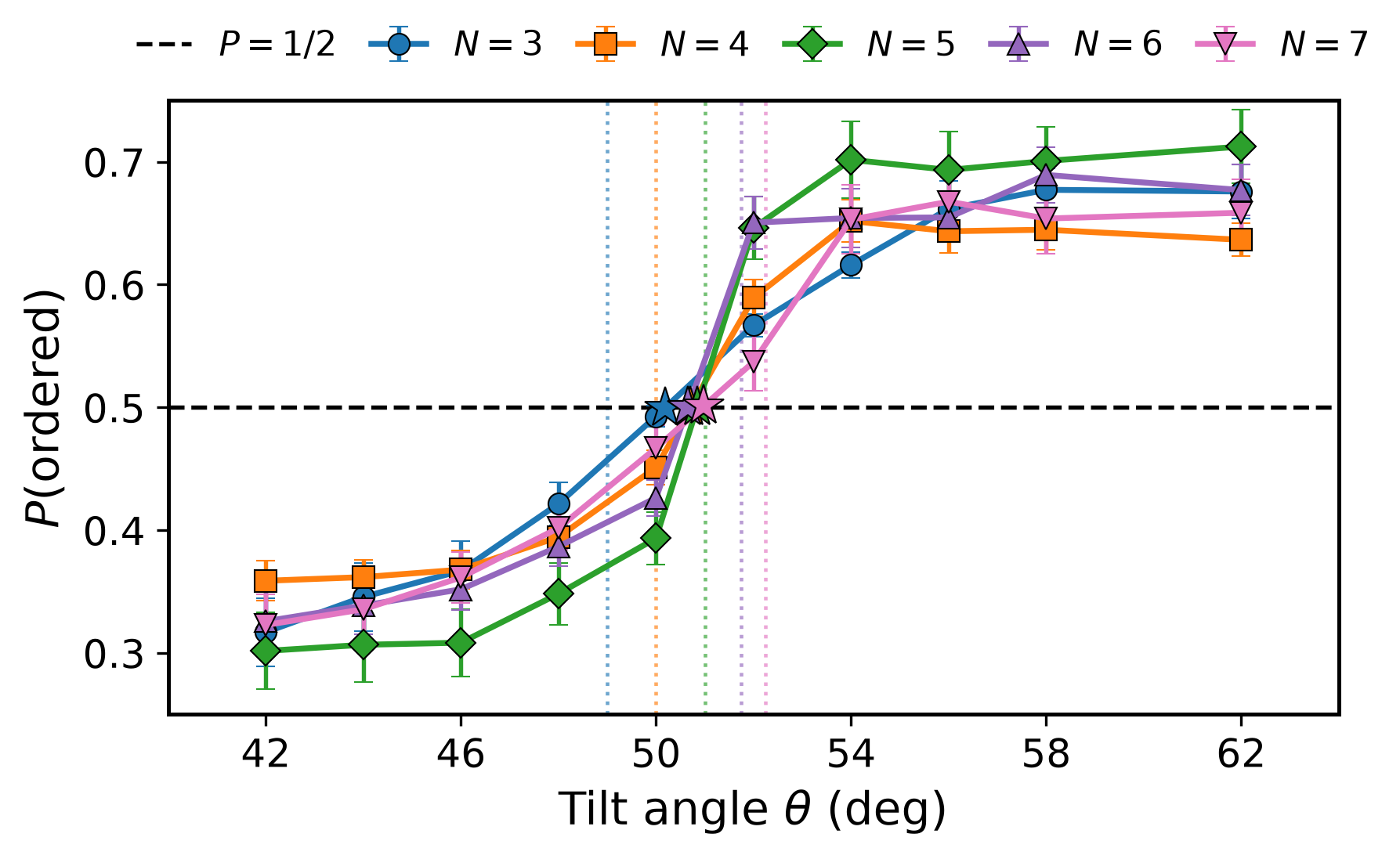}
\caption{(Color online) Network output for the dipolar check. $P({\rm
ordered})$ versus tilt angle for $N=3$ (circles), $4$ (squares), $5$
(diamonds), $6$ (upward triangles), $7$ (downward triangles), averaged over
eight training seeds (error bars: standard error), all evaluated on held-out
angles. Stars mark the $P=1/2$ crossings; dotted vertical lines mark the ED
gap minima for $N=3$--$7$ from left to right.}
\label{fig:dipoleml}
\end{figure}

Panel~(b) is computed directly from the zeros without a network; the
classifier enters in panel~(c), where we use the same machine-learning
protocol as in the main text: an MLP with one hidden layer of $64$ ReLU
units, Adam, $L_2$ penalty $10^{-3}$, early stopping, $400$ iterations and
eight training seeds, with $\theta_c$ from linear interpolation of
$P({\rm ordered})=1/2$ over held-out angles and $95\%$ bootstrap
intervals. Angles $42^\circ$--$62^\circ$ are withheld (training uses
$\theta\leq38^\circ$ and $\theta\geq64^\circ$), so the plotted curves are
genuine predictions. The only change is the input: displacements are normalized to
the unit circle, so the $32\times32$ image carries only $\arg\zeta$.
This removes the smooth radial drift induced by the tilt, which otherwise
shifts the crossing appreciably; the architecture, loss and crossing
criterion remain identical to the main text.

The crossing follows the independently determined gap minimum at every size
(Fig.~\ref{fig:dipoleml}, Fig.~\ref{fig:dipole}(c)). The criterion thus
applies to a different interaction, with the same finite-size caveat as in
the main text.

\end{document}